\pdfoutput=1 
\documentclass[aps,prd,twocolumn,superscriptaddress,amsfont,graphicx,nofootinbib,preprintnumbers]{revtex4}
\usepackage{amsmath,amssymb}
\usepackage{graphicx}
\usepackage{hyperref}
\usepackage{orcidlink}
\usepackage{etoolbox}
\usepackage{tikz}
\usepackage{fontawesome5}   
\AtBeginEnvironment{thebibliography}{\interlinepenalty=10000}

\newcommand{\eps}{\epsilon}
\newcommand{\gE}{\gamma_E}
\newcommand{\cD}{\mathcal{D}}
\newcommand{\cI}{\mathcal{I}}
\newcommand{\HF}[5]{{}_{#1}F_{#2}\!\left[\begin{matrix}#3\\#4\end{matrix}\,\middle|\,#5\right]}
\newcommand{\KK}[5]{\mathcal{K}\!\left[\begin{matrix}#1\\#2\end{matrix}\,\middle|\,\begin{matrix}#3\\#4\end{matrix}\,\middle|\,#5\right]}
\newcommand{\TT}[7]{\mathcal{S}\!\left[\begin{matrix}#1\\#2\end{matrix}\,\middle|\,\begin{matrix}#3\\#4\end{matrix}\,\middle|\,\begin{matrix}#5\\#6\end{matrix}\,\middle|\,#7\right]}
\newcommand{\gitrepo}{https://github.com/Piotr-Bargiela/ClosedLoop}

\begin{document}
\raggedbottom
\makeatletter
\def\bibsection{\par\begingroup\baselineskip26\p@\bib@device{\hsize}{72\p@}\endgroup\nobreak\@nobreaktrue\addvspace{19\p@}}
\makeatother
\predisplaypenalty=0
\postdisplaypenalty=10000

\title{Massless planar double box Feynman integral in closed form}
\author{Piotr Bargie\l{}a\,\orcidlink{0000-0002-3646-5892}}
\email{piotr.bargiela@stonybrook.edu}
\affiliation{C.N. Yang Institute for Theoretical Physics, Stony Brook University, Stony Brook, NY 11794-3840, USA}

\begin{abstract}
We present the massless planar double box master Feynman integrals in closed form for arbitrary space-time dimension and kinematics, without any expansion.
In the Euclidean region, the solution to the corresponding differential equation is given by Gauss, Kamp\'e de F\'eriet, and Srivastava hypergeometric functions.
We also investigate the singularities of the double box in the space-time dimension and its kinematic limits.
\end{abstract}

\maketitle

\tableofcontents

\allowdisplaybreaks

\section{Introduction}\label{sec:intro}

Multi-loop Feynman integrals are a key ingredient of high-precision theoretical predictions in perturbative Quantum Field Theory (QFT).
The precision of such predictions is often limited by how well the Feynman integrals can be evaluated.
One of the difficulties in their evaluation is that generic loop integrals diverge in integer space-time dimensions, both in the ultraviolet and infrared regions.
We can make them well defined, e.g., with dimensional regularization, in which the integrals are continued to $d=4-2\eps$.
For reviews of major recent progress in providing Feynman integrals for collider phenomenology, see Refs~\cite{Heinrich:2020ybq,Bourjaily:2022bwx}.
In this work, we present the solution to the double box integral in a closed form for any $d$.

Most multi-loop results are Laurent series in $\eps$, truncated at the order that a given application needs.
A particularly convenient approach to calculating scalar Feynman integrals in this expansion is the canonical differential equation method~\cite{Kotikov:1990kg,Remiddi:1997ny,Gehrmann:1999as,Henn:2013pwa}. 
It expresses the master integrals coupled in the system of equations in terms of iterated integrals~\cite{Chen1977}.
Alternative approaches include Mellin--Barnes representations~\cite{Usyukina1975,Smirnov:1999gc,Tausk:1999vh}, sector decomposition~\cite{Hepp1966,BinothHeinrich2000}, and the Auxiliary Mass Flow method~\cite{Liu:2017jxz}.

Results valid for arbitrary $\eps$ are much rarer, and they are usually given by hypergeometric functions of one or more variables, see Refs~\cite{Kalmykov:2020cqz,Blumlein:2021hbq} for reviews.
Such closed forms are known, e.g., for the one-loop scalar integrals with up to four external legs and arbitrary masses, which follow from difference equations in the space-time dimension~\cite{Tarasov:1996br,FleischerJegerlehnerTarasov2003}, and for several two-loop four-point integrals, among them the lower-sector integrals of the double box~\cite{Anastasiou:1999ui,Anastasiou:pentabox} and the six-propagator nonplanar double box~\cite{Suzuki:2001yf}.
In general, one systematic route to results valid for arbitrary $\eps$ is to view a Feynman integral as a solution of a Gel'fand--Kapranov--Zelevinsky system, i.e., of a set of linear partial differential equations that generalizes the hypergeometric differential equation to many variables~\cite{delaCruz2019}.
The solutions of such a system are multivariate hypergeometric series of Horn type~\cite{Klausen2020}.
Alternatively, dimensional recurrence~\cite{Tarasov:1996br} relating integrals in $d$ and $d\pm2$ dimensions can be solved using the analytic properties of the integrals as functions of complex $d$~\cite{Lee2010}.

The massless planar double box integral contributes to the calculation of any generic massless four-particle scattering.
Its Laurent expansion in $\eps$ was first obtained through the finite part from a Mellin--Barnes representation~\cite{Smirnov:1999gc}.
This was extended to double boxes with arbitrary powers of the propagators and with numerators~\cite{Smirnov:1999wz,Anastasiou:2000mf}.
The canonical differential equation of Ref.~\cite{Henn:2013pwa} gives the double box to any order in $\eps$ in terms of harmonic polylogarithms.
For arbitrary $\eps$, the known results for the double box itself are a multiple Mellin--Barnes integral~\cite{Smirnov:1999gc}, its maximal cut~\cite{Bosma:2017ens}, and the second-order differential operator that annihilates this cut~\cite{delaCruz:2024xit}.
Beyond two loops, massless planar four-point ladder Feynman integrals are known as an expansion in $\eps$ at three~\cite{Smirnov:2003vi,Henn:2020lye,Bargiela:2021wuy}, four~\cite{Bargiela:2024hgt,Cesinger:2026hpa}, and five~\cite{Cesinger:2026hpa} loops.

Obtaining Feynman integral results valid for arbitrary dimension is important for multiple reasons.
Mathematically, keeping $d$ general makes the regions of convergence of the hypergeometric series and the analytic continuation between kinematic regions transparent~\cite{Anastasiou:1999ui,FleischerJegerlehnerTarasov2003}.
In addition, it allows a deeper understanding of the algebraic and analytic structure of the integrals and their cuts within the topology via the diagrammatic coaction approach~\cite{Abreu:2017enx,Abreu:2021vhb,Gardi:2022khw}.
Physically, the same Feynman integrals appear in QFTs in different space-time dimensions, which describe phenomena in various fields, see examples in Refs~\cite{Bern:1998ug,Chen:2011vv,Bianchi:2012ez,Bern:2012di,Bork:2013wga}, and each of these applications needs a Laurent expansion around a different dimension~\cite{Tarasov:1996br}.
The closed form gives the coefficients of this expansion to any order, e.g., with the methods developed for the $\eps$ expansion of hypergeometric functions~\cite{Kalmykov:2020cqz,Blumlein:2021hbq}.

\section{Solution}\label{sec:solution}

\subsection{Double box integral}\label{sec:dbox}

Consider the planar double box integral family
\begin{equation}\label{eq:family}
\begin{split}
&\begin{tikzpicture}[baseline=(current bounding box.center),scale=0.62,line width=0.7pt]
	\draw (0,0) rectangle (2,1);
	\draw (1,0) -- (1,1);
	\draw (0,0) -- (-0.45,-0.45) node[left,inner sep=1pt] {\footnotesize $p_1$};
	\draw (0,1) -- (-0.45,1.45) node[left,inner sep=1pt] {\footnotesize $p_2$};
	\draw (2,1) -- (2.45,1.45) node[right,inner sep=1pt] {\footnotesize $p_3$};
	\draw (2,0) -- (2.45,-0.45) node[right,inner sep=1pt] {\footnotesize $p_4$};
	\node at (1,-1.25) {};
\end{tikzpicture} \\
\cI_{\{n_i\}}=&\int D^dk_1\,D^dk_2\;\prod_{i=1}^{9}\cD_i^{-n_i},
\end{split}
\end{equation}
\noindent with the loop-integration measure $D^dk_l=e^{\eps\gE}\,d^dk_l/(i\pi^{d/2})$, and the nine inverse propagators $\cD_1=-k_1^2$, $\cD_2=-(k_1+p_1)^2$, $\cD_3=-(k_1+p_{12})^2$, $\cD_4=-(k_1+p_{123})^2$, $\cD_5=-k_2^2$, $\cD_6=-(k_2+p_1)^2$, $\cD_7=-(k_2+p_{12})^2$, $\cD_8=-(k_2+p_{123})^2$, and $\cD_9=-(k_1-k_2)^2$. The external momenta are massless and all incoming, $p_i^2=0$, with $p_{12}=p_1+p_2$ and $p_{123}=p_1+p_2+p_3$, and we use the Mandelstam invariants $s=(p_1+p_2)^2$ and $t=(p_2+p_3)^2$, with $s+t+u=0$. Seven of these inverse propagators are those of the double box, while $\cD_4$ and $\cD_6$ are irreducible scalar products. After normalization, the integrals depend on $s$ and $t$ only through the ratio $x=t/s$. We work in the Euclidean region $s<0$, $t<0$, where $x>0$ and $u=-s-t>0$. The planar double box has cuts only in the $s$ and $t$ channels, and it is real in this region. The double box is the master integral
\begin{equation}\label{eq:f7}
f_7=-\eps^{4}(-s)^{2+2\eps}\,t\;\cI_{1,1,1,0,1,0,1,1,1},
\end{equation}
\noindent of the canonical basis $f_1,\dots,f_8$ of Ref.~\cite{Henn:2013pwa}, which is normalized such that its differential equation is in canonical form, see eq.~\eqref{eq:DE} below. We express all master integrals in units of $c=e^{2\eps\gE}\,\Gamma_{-1}^{3}\,\Gamma_{2}/\Gamma_{-3}$, where we use the shorthand $\Gamma_n=\Gamma(1+n\eps)$.

\subsection{Homogeneous maximal cut solution}\label{sec:hom}

We first solve the differential equation of the double box on its maximal cut, denoted by $|_m$, on which all integrals with fewer than seven different propagators vanish. Only $f_7$ and $f_8$ then remain, and the canonical differential equation of Ref.~\cite{Henn:2013pwa} reduces to the $2\times2$ system
\begin{equation}\label{eq:DEmax}
\begin{aligned}
\partial_x\begin{pmatrix}f_7\\ f_8\end{pmatrix}\bigg|_m={}&\eps\,\bigg[\frac{1}{x}\begin{pmatrix}-2&0\\ 1&1\end{pmatrix}\\
&+\frac{1}{1+x}\begin{pmatrix}2&2\\ -1&-1\end{pmatrix}\bigg]\begin{pmatrix}f_7\\ f_8\end{pmatrix}\bigg|_m.
\end{aligned}
\end{equation}
We decouple it by diagonalization. This gives the second-order homogeneous equation
\begin{equation}\label{eq:Lmax}
L\,f_7\big|_m=0,
\end{equation}
\noindent with the operator
\begin{equation}\label{eq:L}
L=(\theta_x+2\eps)(\theta_x-1-\eps)+x\,\theta_x^{2},\qquad \theta_x=x\,\partial_x.
\end{equation}
The operator $L$ is of Gauss hypergeometric type. The maximal cut of the double box in $d$ dimensions was computed in terms of Gauss hypergeometric functions of $t/s$ in Ref.~\cite{Bosma:2017ens}, and the operator $L$, acting on $f_7/x$, was derived with an extension of the Griffiths--Dwork pole reduction in Ref.~\cite{delaCruz:2024xit}. We write the general solution of eq.~\eqref{eq:Lmax} in a form that converges in the whole Euclidean region,
\begin{equation}\label{eq:homsol}
\begin{aligned}
f_7\big|_m=c\,\bigg[&\tau_1\Big(\frac{x}{1+x}\Big)^{-2\eps}\HF21{-2\eps,\;-\eps}{-3\eps}{\frac{x}{1+x}}\\
&+\tau_2\Big(\frac{x}{1+x}\Big)^{1+\eps}\HF21{1+\eps,\;1+2\eps}{2+3\eps}{\frac{x}{1+x}}\bigg],
\end{aligned}
\end{equation}
where $c$ is the normalization defined above and $\tau_1$, $\tau_2$ are two integration constants, which we fix in eq.~\eqref{eq:result} below.

\subsection{Inhomogeneous differential equation}\label{sec:inhom}

Away from the maximal cut, the eight master integrals obey the canonical differential equation
\begin{equation}\label{eq:DE}
\partial_x\vec f=\eps\left(\frac{a}{x}+\frac{b}{1+x}\right)\vec f,
\end{equation}
\noindent where $a$ and $b$ are the constant $8\times8$ matrices of Ref.~\cite{Henn:2013pwa}. Eliminating $f_8$ as on the maximal cut, we obtain the inhomogeneous equation for the double box,
\begin{equation}\label{eq:scalar}
L\,f_7=\eps(1+3\eps)\big(3f_1+3f_2-4f_5-12f_6\big)-4\eps^{2}x\,f_4,
\end{equation}
\noindent with the same operator $L$ as in eq.~\eqref{eq:L}. Its source is a linear combination of five subsector master integrals $f_1$, $f_2$, $f_4$, $f_5$, and $f_6$. Conversely, row 7 of eq.~\eqref{eq:DE} gives $f_8$ in terms of the remaining seven master integrals,
\begin{equation}\label{eq:f8}
\begin{aligned}
f_8={}&\frac{1+x}{2\eps}\,\partial_xf_7+\frac1x\Big(f_7+\frac32f_1+\frac32f_2-2f_5-6f_6\Big)\\
&-\frac32f_2-3f_3-f_4.
\end{aligned}
\end{equation}

The subsector master integrals are known in their closed form~\cite{Anastasiou:1999ui,Anastasiou:pentabox}. In the Euclidean region, they read
\begin{align}
f_1={}&c\,x^{-2\eps},\notag\\
f_2={}&c,\notag\\
f_3={}&-c\,\frac{\Gamma_1\Gamma_{-2}}{4\Gamma_{-1}},\notag\\
f_4={}&-c\,\frac{\Gamma_1^{2}\,\Gamma_{-1}\,\Gamma_{-3}}{\Gamma_2\,\Gamma_{-2}^{2}} \,,\notag\\
\frac{f_5}{c}={}&-\frac{3\eps\,\Gamma_1\Gamma_{-2}}{4(1+2\eps)\Gamma_{-1}}\,\frac{x}{1+x}\;\HF21{1,\;1+\eps}{2+2\eps}{\frac{x}{1+x}}\notag\\*[2pt]
&-\frac{3\eps}{2(1+\eps)}\,\frac{x^{-2\eps}}{1+x}\;\HF21{1,\;1+\eps}{2+\eps}{\frac{1}{1+x}}\notag\\*[2pt]
&+\frac94\,\frac{\Gamma_1\Gamma_{-1}\Gamma_2\Gamma_{-2}}{\Gamma_3\Gamma_{-3}}\;x^{-2\eps}(1+x)^{\eps} \,,\notag\\
\frac{f_6}{c}={}&\frac14\,\HF21{1,\;2\eps}{1+2\eps}{\frac{x}{1+x}}+\frac14\,x^{-2\eps}\,\HF21{1,\;2\eps}{1+2\eps}{\frac{1}{1+x}}\notag\\*[2pt]
&-\pi\eps\cot(2\pi\eps)\;x^{-2\eps}(1+x)^{2\eps}.\label{eq:f123456}
\end{align}
The integrals $f_5$ and $f_6$ obey first-order equations, rows 5 and 6 of eq.~\eqref{eq:DE}, which can be solved using the condition that the integrals have no singularity at $u=0$.

\subsection{Kamp\'e de F\'eriet and Srivastava hypergeometric functions}\label{sec:functions}
The particular solution of eq.~\eqref{eq:scalar} relies on an elementary property of Gauss-type equations with a power-series source. Consider the equation
\begin{equation}\label{eq:lemmaeq}
\begin{aligned}
&\big[(\theta_z+A_1)(\theta_z+A_2)-z\,(\theta_z+B_1)(\theta_z+B_2)\big]F\\
&\quad=z^{\rho}\sum_{r=0}^{\infty}\sigma_r\,z^{r},\qquad \theta_z=z\,\partial_z,
\end{aligned}
\end{equation}
\noindent with constants $A_1$, $A_2$, $B_1$, $B_2$, $\rho$ and source coefficients $\sigma_r$. Its particular solution of the power-series (Frobenius) form $F=z^{\rho}\sum_nF_n\,z^n$ is the double series
\begin{equation}\label{eq:lemma}
\begin{aligned}
F={}&z^{\rho}\sum_{n=0}^{\infty}z^{n}\sum_{r=0}^{n}\sigma_r\\
&\times\frac{(\rho+r+B_1)_{n-r}\,(\rho+r+B_2)_{n-r}}{(\rho+r+A_1)_{n-r+1}\,(\rho+r+A_2)_{n-r+1}},
\end{aligned}
\end{equation}
\noindent where $(a)_n=\Gamma(a+n)/\Gamma(a)$
\noindent is the Pochhammer symbol. This can be verified by inserting the ansatz into eq.~\eqref{eq:lemmaeq}, thus obtaining the two-term recursion
\begin{equation}\label{eq:rec}
\begin{aligned}
&(\rho+n+A_1)(\rho+n+A_2)\,F_n\\
&-(\rho+n-1+B_1)(\rho+n-1+B_2)\,F_{n-1}=\sigma_n,
\end{aligned}
\end{equation}

\noindent with $F_{-1}=0$. Eq.~\eqref{eq:lemma} solves it. Eq.~\eqref{eq:lemma} holds provided that neither $\rho+A_1$ nor $\rho+A_2$ is zero or a negative integer, so that no denominator vanishes.

If $\sigma_r$ is a hypergeometric term, i.e., if $\sigma_{r+1}/\sigma_r$ is a rational function of $r$, eq.~\eqref{eq:lemma} is a Kamp\'e de F\'eriet function~\cite{KdF1921,AppellKdF} with coinciding arguments. All functions of this type that we need are covered by
\begin{equation}\label{eq:Kdef}
\begin{aligned}
&\KK{a_1,\;a_2}{\alpha_1,\;\alpha_2}{b_1,\dots,b_q}{\beta_1,\dots,\beta_{q-1}}{z}\\[2pt]
&\quad=\sum_{n=0}^{\infty}\frac{(a_1)_n(a_2)_n}{(\alpha_1)_n(\alpha_2)_n}\,z^{n}\sum_{r=0}^{n}\frac{(b_1)_r\cdots(b_q)_r}{(\beta_1)_r\cdots(\beta_{q-1})_r\;r!},
\end{aligned}
\end{equation}
\noindent which is a Kamp\'e de F\'eriet function in the general form of Ref.~\cite{SrivastavaKarlsson}, with both arguments equal to $z$. The function $\mathcal K$ obeys an equation of the form of eq.~\eqref{eq:lemmaeq},
\predisplaypenalty=10000
\begin{equation}\label{eq:Keq}
\begin{split}
&\big[(\theta_z+\alpha_1-1)(\theta_z+\alpha_2-1)-z(\theta_z+a_1)(\theta_z+a_2)\big]\mathcal K \\
&=(\alpha_1-1)(\alpha_2-1) \\
&\times\HF{q+2}{q+1}{a_1,\,a_2,\,b_1,\dots,b_q}{\alpha_1-1,\,\alpha_2-1,\,\beta_1,\dots,\beta_{q-1}}{z},
\end{split}
\end{equation}
\predisplaypenalty=0
\noindent whose source is a generalized hypergeometric function.

If the source coefficients $\sigma_r$ are themselves partial sums of a hypergeometric series, eq.~\eqref{eq:lemma} produces one more nested sum. This happens for one term of the result in eq.~\eqref{eq:result} below. We denote the resulting triple series by
\begin{equation}\label{eq:Sdef}
\begin{aligned}
&\TT{a_1,\;a_2}{\alpha_1,\;\alpha_2}{b_1,\dots,b_q}{\beta_1,\dots,\beta_{q-1}}{c_1,\dots,c_p}{\gamma_1,\dots,\gamma_{p-1}}{z}\\[2pt]
&=\sum_{n=0}^{\infty}\frac{(a_1)_n(a_2)_n}{(\alpha_1)_n(\alpha_2)_n}\,z^{n}\sum_{r=0}^{n}\frac{(b_1)_r\cdots(b_q)_r}{(\beta_1)_r\cdots(\beta_{q-1})_r\;r!} \\
&\times\sum_{m=0}^{r}\frac{(c_1)_m\cdots(c_p)_m}{(\gamma_1)_m\cdots(\gamma_{p-1})_m\;m!}.
\end{aligned}
\end{equation}
This is a special case of the general Srivastava triple hypergeometric series $F^{(3)}[x,y,z]$ of Ref.~\cite{Srivastava1967} at coinciding arguments $x=y=z$. For numerical evaluation, a recursion
\begin{equation}\label{eq:Srec}
\begin{aligned}
&(n+2+2\eps)^{2}\,\mathcal S_n=(n+1)(n+1+\eps)\,\mathcal S_{n-1}\\
&\quad+4(1+\eps)^{3}(1+2\eps)\sum_{m=0}^{n}\frac{1}{(m+1+\eps)(m+1+2\eps)},\\[2pt]
\end{aligned}
\end{equation}
with $\mathcal S_{-1}=0$, is more efficient than the nested sum $\mathcal{S}=\sum_{n=0}^{\infty}\mathcal S_n\,z^{n}$ in eq.~\eqref{eq:result}.

\subsection{Result}\label{sec:result}

The general solution of eq.~\eqref{eq:scalar} is the homogeneous solution~\eqref{eq:homsol} plus a particular solution. Since $L$ is linear, we construct the particular solution term by term in the source by collecting power functions of $x$. The resulting closed form of the double box reads
\begin{widetext}
\begin{align}
\frac{f_7}{c}={}&\frac{f_7\big|_m}{c}\nonumber\\[2pt]
&-\frac{4\eps\,\Gamma_1^{2}\,\Gamma_{-1}\,\Gamma_{-3}}{(1+2\eps)\,\Gamma_2\,\Gamma_{-2}^{2}}\,\frac{x}{1+x}\;\KK{1,\;1+\eps}{2+2\eps,\;1-\eps}{1+2\eps,\;-\eps}{1+\eps}{\frac{x}{1+x}}\nonumber\\[2pt]
&+\frac{6\eps(1+3\eps)}{(1+2\eps)^{2}}\,\frac{x}{1+x}\,\bigg\{\KK{1,\;1+\eps}{2+2\eps,\;1-\eps}{1+2\eps,\;1+2\eps,\;-\eps}{2+2\eps,\;1+\eps}{\frac{x}{1+x}}\nonumber\\[2pt]
&\hspace{5.2em}-\frac{\Gamma_1\,\Gamma_{-2}}{2\,\Gamma_{-1}}\;\KK{1,\;1+\eps}{2+2\eps,\;1-\eps}{1+2\eps,\;-\eps}{2+2\eps}{\frac{x}{1+x}}\bigg\}\nonumber\\[2pt]
&+\frac{3\eps^{3}(1+3\eps)}{2(1+\eps)^{3}(1+2\eps)}\;\frac{x^{-2\eps}}{(1+x)^{2}}\;\TT{2,\;2+\eps}{3+2\eps,\;3+2\eps}{1,\;2+2\eps,\;2+2\eps}{2,\;2+\eps}{1,\;1+\eps,\;1+2\eps}{2+\eps,\;2+2\eps}{\frac{1}{1+x}}\nonumber\\[2pt]
&-\frac{9\eps(1+3\eps)\,\Gamma_1\Gamma_{-1}\Gamma_2\Gamma_{-2}}{(1+\eps)^{2}\,\Gamma_3\Gamma_{-3}}\;x^{-2\eps}(1+x)^{\eps-1}\;\KK{1,\;1-\eps}{2+\eps,\;2+\eps}{1+\eps,\;1+\eps}{1-\eps}{\frac{1}{1+x}}\nonumber\\[2pt]
&+12\pi\eps^{2}(1+3\eps)\cot(2\pi\eps)\;x^{-2\eps}(1+x)^{2\eps-1}\;\KK{1-2\eps,\;1-\eps}{2,\;2}{1,\;1,\;1}{1-2\eps,\;1-\eps}{\frac{1}{1+x}} \,, \nonumber\\
\begin{pmatrix}\tau_1\\[4pt] \tau_2\end{pmatrix}={}&
\begin{pmatrix}
	\Gamma_1\Gamma_{-1}\Gamma_3\Gamma_{-3}-\dfrac32\,\Gamma_2^{2}\Gamma_{-2}^{2}+12\pi\eps^{2}\cot(2\pi\eps)\big[\psi(1+\eps)-\psi(2+3\eps)\big]\\[10pt]
	\dfrac{2\eps\,\Gamma_{-3}}{1+3\eps}\bigg[\dfrac{4\,\Gamma_1^{4}\Gamma_{-1}^{2}\Gamma_{-3}}{3\,\Gamma_2\Gamma_{-2}^{3}}-\dfrac{2\,\Gamma_1^{3}\Gamma_{-1}\Gamma_2}{\Gamma_3\Gamma_{-2}}+\dfrac{\eps\,\Gamma_1\Gamma_2^{2}}{\Gamma_{-1}\Gamma_3}\big[\psi(2+3\eps)-\psi(1+\eps)\big]\bigg]
\end{pmatrix}\nonumber\\[8pt]
&+\begin{pmatrix}
	\dfrac{3(1+3\eps)\,\Gamma_2\Gamma_{-2}^{3}\Gamma_3}{4(1+2\eps)\,\Gamma_{-1}} & \dfrac{27(1+3\eps)\,\Gamma_1^{3}\Gamma_{-2}^{3}}{4(1+2\eps)\,\Gamma_3\Gamma_{-3}^{2}} & -\dfrac{6\pi\eps(1+3\eps)\cot(2\pi\eps)\,\Gamma_3}{(1+\eps)\,\Gamma_1\Gamma_2} & \dfrac{12\pi\eps^{2}(1+2\eps)^{2}\cot(2\pi\eps)}{(1+\eps)(2+3\eps)}\\[12pt]
	\dfrac{2\eps\,\Gamma_1^{3}\Gamma_{-3}}{1+2\eps} & 0 & -\dfrac{4\pi\eps^{2}\cot(2\pi\eps)\,\Gamma_{-3}}{(1+\eps)\,\Gamma_{-1}\Gamma_{-2}} & -\dfrac{2\eps^{2}(1+2\eps)^{2}\,\Gamma_1\Gamma_2^{2}\Gamma_{-3}}{(1+\eps)(1+3\eps)(2+3\eps)\,\Gamma_{-1}\Gamma_3}
\end{pmatrix}\nonumber\\[8pt]
&\times\begin{pmatrix}
	\HF32{-\eps,\;1+\eps,\;1+2\eps}{1,\;2+2\eps}{1}\\[10pt]
	\HF32{-\eps,\;1+\eps,\;1+\eps}{1-\eps,\;2+2\eps}{1}\\[10pt]
	\HF32{1,\;1,\;-2\eps}{1-2\eps,\;2+\eps}{1}\\[10pt]
	\HF43{1,\;1,\;2+2\eps,\;2+2\eps}{2,\;2+\eps,\;3+3\eps}{1}
\end{pmatrix},\label{eq:result}
\end{align}
\end{widetext}
where $\psi(z)=\partial_z\ln\Gamma(z)$ is the digamma function.
Eq.~\eqref{eq:result} holds in the whole Euclidean region $x>0$, i.e., every series converges and every term is real. 
It holds for $\eps>-1$, where the hypergeometric values at unit argument in eq.~\eqref{eq:result} converge.
The functional dependence outside of this region of validity can be obtained by an analytic continuation.
The constants $\tau_1$ and $\tau_2$ can be fixed by the condition that the double box has no singularity at $u=0$, as in Ref.~\cite{Henn:2013pwa}. 
Indeed, near $x=-1$, the solutions behave as $(1+x)^{0}$ or $(1+x)^{\eps}$, and the coefficient of $(1+x)^{\eps}$ must vanish. 
Since $x^{-2\eps}$ acquires a phase on the way from $x>0$ to $x=-1$, this is one complex condition. 
Its real and imaginary parts fix the two real constants.
Note that the Srivastava function $\mathcal{S}$ arises from an analytic continuation to the Euclidean region.
We provide all eight master integral solutions~\eqref{eq:f8}, \eqref{eq:f123456}, and~\eqref{eq:result} in their closed form in a computer-readable format in the ancillary material that accompany this submission.

\subsection{Properties and checks}\label{sec:properties}

\begin{figure}[h]
	\centering
	\includegraphics[width=\columnwidth]{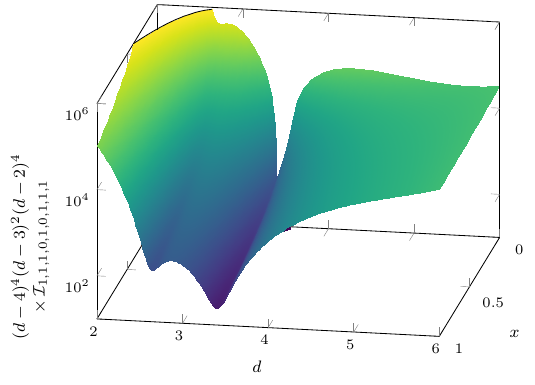}
	\caption{The double box integral at $s=-1$ multiplied by its poles.}
	\label{fig:surface}
\end{figure}

We plot the double box multiplied by its poles in Fig.~\ref{fig:surface}.
We performed several checks of the properties of our formula~\eqref{eq:result}.
Firstly, its expansion around $d=4$ reproduces the results of Refs~\cite{Smirnov:1999gc,Henn:2013pwa}, while its expansion around $d=3$ agrees through the finite part with the result of Ref.~\cite{Bianchi:2012ez}.
Secondly, the double box integral is finite at all non-integer $d$ and for $4<d<7$.
It has an ultraviolet pole at every integer $d\ge7$, simple at odd $d$ 
\begin{equation}\label{eq:poleUVodd}
	\begin{split}
		&\lim_{d\to7+2n}(d-7-2n)\,\cI_{1,1,1,0,1,0,1,1,1}\\
		&=\frac{48\pi\,e^{-(2n+3)\gE}\,(6n+7)\,((2n+1)!)^{2}\,(3n+5)!}{((n+1)!)^{3}\,(6n+10)!}\,s^{2n}\\
		&\times\bigg\{\frac{(-1)^{n+1}\,2^{4n+4}\,((n+1)!)^{2}}{(2n+2)!}\\
		&\times\KK{1,\;1}{-2n-1,\;n+\frac52}{n+\frac32,\;-n-\frac12,\;-2n-2}{1,\;-2n-1}{-\frac{t}{s}}\\
		&-\KK{1,\;1}{-2n-1,\;n+\frac52}{n+\frac32,\;-2n-2}{-2n-1}{-\frac{t}{s}}\bigg\},
	\end{split}
\end{equation}
and double at even $d$
\begin{equation}\label{eq:poleUVeven}
	\begin{split}
		&\lim_{d\to8+2n}(d-8-2n)^{2}\,\cI_{1,1,1,0,1,0,1,1,1}\\
		&=\frac{4\,e^{-(2n+4)\gE}\,(n!)^{2}\,(n+1)!}{(2n+3)!\,(3n+4)!}\,s^{n+1}\,t^{n}\\
		&\times\KK{n+3,\;-2n-2}{-n,\;-n}{-n-1,\;-n-1,\;n+2}{-2n-2,\;n+3}{-\frac{s}{t}},
	\end{split}
\end{equation}
in agreement with Ref.~\cite{Bern:1998ug}, where $n$ is a non-negative integer.
Note that the outer sums of the functions $\mathcal K$ of eq.~\eqref{eq:Kdef} are truncated after their first $2n+1$ terms in eq.~\eqref{eq:poleUVodd} and after their first $n+1$ terms in eq.~\eqref{eq:poleUVeven}, where $n$ is defined in eq.~\eqref{eq:Kdef}.
At every integer $d\le4$, it has an infrared pole, double at odd $d$
\begin{equation}\label{eq:poleIRodd}
	\begin{split}
		&\lim_{d\to3-2n}(d-3+2n)^{2}\,\cI_{1,1,1,0,1,0,1,1,1}\\
		&=\frac{12\pi\,e^{(2n+1)\gE}\,(n!)^{3}\,(6n+2)!}{(2n+1)\,((2n)!)^{2}\,(3n+1)!}\,\frac{(s+t)^{2n+1}}{s^{2n+3}\,t^{2n+2}}\\
		&\times\HF21{-2n-1,\;-n-\frac12}{-3n-\frac32}{\frac{t}{s+t}},
	\end{split}
\end{equation}
and of fourth order at even $d$
\begin{equation}\label{eq:poleIReven}
	\begin{split}
		&\lim_{d\to4-2n}(d-4+2n)^{4}\,\cI_{1,1,1,0,1,0,1,1,1}\\
		&=-\frac{64\,e^{2n\gE}\,(2n)!\,(3n)!}{(n!)^{3}}\,\frac{(s+t)^{2n}}{s^{2n+2}\,t^{2n+1}}\\
		&\times\HF21{-2n,\;-n}{-3n}{\frac{t}{s+t}}.
	\end{split}
\end{equation}
The positions of these singularities and upper bounds on their orders can also be found without eq.~\eqref{eq:result}, from the facets of the Newton polytope of the Symanzik polynomials of the double box~\cite{NilssonPassare2013,BerkeschForsgardPassare2014,Schultka:2018nrs,Klausen2020}.
Thirdly, in the limit of small $t$ at fixed $s$, i.e., $t/s=x\to0$, which corresponds to the high-energy (Regge) limit, eq.~\eqref{eq:result} gives
\predisplaypenalty=10000
\begin{equation}\label{eq:regge}
\begin{split}
f_7\overset{x\to0}{=}{}&c\,x^{-2\eps}\Big\{\tau_1+\eps\big[3+6\eps\big(\psi(1-\eps)-\psi(1-2\eps)\big)\big]\\
&\times\Big(\ln x+\frac{1}{1+3\eps}\Big)\\
&-6\eps^{2}\big[\psi(1+2\eps)-\psi(1)\big]\big[\psi(1+2\eps)-\psi(1+\eps)\big]\\
&-6\pi\eps^{2}\big[\cot(\pi\eps)+\cot(2\pi\eps)\big]\\
&\times\big[\psi(1)-2\psi(1+\eps)+\psi(2+3\eps)\big]\\
&+\frac{12\pi\eps^{2}(1+\eps)(1+2\eps)}{2+3\eps}\cot(2\pi\eps)\\
&\times\HF43{1,\;1,\;2+\eps,\;2+2\eps}{2,\;2,\;3+3\eps}{1}\\
&-\frac{6\eps^{2}(1+\eps)}{2+3\eps}\,\HF43{1,\;1,\;1,\;2+\eps}{2,\;2,\;3+3\eps}{1}\\
&-\frac{6\eps^{3}}{(1+\eps)(1+2\eps)^{2}}\,\KK{1+\eps,\;1+2\eps}{2+\eps,\;2+2\eps}{1,\;1+2\eps}{2+2\eps}{1}\\
&+\frac{3\eps^{2}(1+2\eps)}{2+3\eps}\,\KK{1,\;2+\eps}{2,\;3+2\eps}{1,\;1,\;2+2\eps}{2,\;3+3\eps}{1}\\
&+O(x\ln x)\Big\}+O(x).
\end{split}
\end{equation}
\predisplaypenalty=0
Through the finite part of the double box, this expansion agrees with the leading term of the small-$x$ expansion of Ref.~\cite{Smirnov:1999wz}.
In the opposite limit of small $s$ at fixed $t$, i.e., $x\to\infty$, eq.~\eqref{eq:result} gives
\predisplaypenalty=10000
\begin{align}
f_7\overset{x\to\infty}{=}{}&c\,\bigg\{\frac{2\eps^{2}\,\Gamma_1^{2}\,\Gamma_{-1}\,\Gamma_{-3}}{\Gamma_2\,\Gamma_{-2}^{2}}\notag\\*
&\times\bigg[\Big(\ln x+2\psi(1)-\psi(1+2\eps)-\psi(1-\eps)-\frac{1}{\eps}\Big)^{2}\notag\\*
&+\frac{2\pi^{2}}{3}-\psi'(1+2\eps)-\psi'(1-\eps)-\frac{1}{\eps^{2}}\bigg]\notag\\
&-\frac{2\eps\,\Gamma_{-3}}{3\,\Gamma_{-1}\Gamma_{-2}}\,\tau_1\notag\\*
&\times\Big[\ln x+2\psi(1)-\psi(1-\eps)-\psi(1-2\eps)-\frac{3}{2\eps}\Big]\notag\\
&+\frac{(1+3\eps)\,\Gamma_3}{\Gamma_1\Gamma_2}\,\tau_2\notag\\*
&\times\big[\ln x+2\psi(1)-\psi(1+\eps)-\psi(1+2\eps)\big]\notag\\
&+\frac{6\eps(1+3\eps)\,\Gamma_2\Gamma_{-1}}{(1+2\eps)\,\Gamma_1}\notag\\*
&\times\bigg[\HF32{1+2\eps,\;1+2\eps,\;-\eps}{2+2\eps,\;1+\eps}{1}\notag\\*
&-\frac{(1+2\eps)\,\Gamma_1^{2}\,\Gamma_2\,\Gamma_{-2}}{2(1+3\eps)\,\Gamma_{-1}\Gamma_3}\bigg]\notag\\*
&\times\bigg[\ln x-2\eps(1+\eps)\,\HF43{1,\;1,\;2+\eps,\;1-2\eps}{2,\;2,\;2}{1}\bigg]\notag\\
&+\frac{3\eps^{2}(1+3\eps)}{(1+\eps)^{2}}\notag\\*
&\times\KK{2+2\eps,\;2+2\eps,\;1-\eps}{3+2\eps,\;2+\eps,\;2}{1,\;1,\;1+\eps}{2+2\eps,\;1-\eps}{1}\notag\\
&-\frac{3\eps^{2}(1+3\eps)\,\Gamma_1\Gamma_{-2}}{2(1+\eps)(1+2\eps)\,\Gamma_{-1}}\notag\\*
&\times\KK{2+2\eps,\;1-\eps}{3+2\eps,\;2}{1,\;1,\;1+\eps}{2+2\eps,\;1-\eps}{1}\notag\\*
&+O\big(x^{-1}\ln^{2}x\big)+O\big(x^{-1-\eps}\ln x\big)\bigg\}.\label{eq:regge2}
\end{align}
\predisplaypenalty=0
Here, the function $\mathcal K$ with three pairs of parameters in its first block is defined as in eq.~\eqref{eq:Kdef} with the additional factor $(a_3)_n/(\alpha_3)_n$ in the sum over $n$, and it is again a Kamp\'e de F\'eriet function.
Through the finite part of the double box, this expansion agrees with the leading term of the large-$x$ expansion of Ref.~\cite{Smirnov:1999gc}.
Finally, we checked eqs~\eqref{eq:f8}, \eqref{eq:f123456}, and~\eqref{eq:result} numerically on a rational grid in $x$ and $\epsilon$ and found at least double-precision agreement with AMFlow~\cite{Liu:2017jxz} for all eight canonical master integrals.
All results and checks are reproducible with the code on GitHub
\href{\gitrepo}{\faGithub}~\footnote{\url{\gitrepo}}.

\section{Conclusions}\label{sec:conclusions}

In this work, we present the massless planar double box master Feynman integrals~\eqref{eq:f8}, \eqref{eq:f123456}, and~\eqref{eq:result} in closed form for arbitrary space-time dimension $d$, without any expansion.
The top sector is expressed in terms of Gauss, Kamp\'e de F\'eriet, and Srivastava hypergeometric functions of one dimensionless kinematic variable $x$.
The result holds in the whole Euclidean region $t/s=x>0$ and for $d<6$, beyond which it can be analytically continued.
We also study the singularities of the double box in around integer dimensions in eqs~\eqref{eq:poleUVodd}--\eqref{eq:poleIReven}, and its kinematic limits in eqs~\eqref{eq:regge} and~\eqref{eq:regge2}.
We provide all master integrals~\eqref{eq:f8}, \eqref{eq:f123456}, and~\eqref{eq:result} in their closed form in the ancillary file.
We also make all results and checks are reproducible with the Wolfram Language code
\href{\gitrepo}{\faGithub}.

There are many ways to extend this work in the future.
For instance, it would be interesting to apply a similar approach to find the closed-form solutions to other Feynman integrals relevant for physical observables.
It would also be worth investigating the application of the diagrammatic coaction to our result.
Moreover, since we provide all the missing master integrals for the planar two-loop four-point massless scattering, amplitudes built from this integral topology can now be obtained in arbitrary dimension.

\paragraph*{Acknowledgements}

This project has been completed almost exclusively by prompting the AI models Claude Opus 5.5 and Fable 5.2, except for the numerical checks and paper draft edits implemented by the human author.
The research of PB was supported by the ETH Zurich grant ID030943.

\bibliographystyle{apsrev4-2}
\bibliography{references}

\end{document}